\documentclass[twocolumn,letterpaper]{IEEEAerospaceCLS}

\usepackage{graphicx}
\usepackage{booktabs}
\usepackage{array}
\usepackage{amsmath}
\usepackage{xcolor}
\usepackage[colorlinks=true, urlcolor=blue, linkcolor=black, citecolor=black]{hyperref}
\newcommand{\est}{\textsuperscript{\,\textit{est.}}}%
\newcommand{\tbm}{\textsuperscript{\,\textit{tbm}}}%

\newcommand{\ignore}[1]{}

\makeatletter
\renewenvironment{biographywithpic}[2]{%
\normalsize\unitlength 1mm\bigskip\parskip=0pt\par
\rule{0pt}{39mm}\vspace{-39mm}\par%
\noindent\setbox0\hbox{#2} %
\ht0=37mm\count10=\ht0\divide\count10 by\baselineskip%
\global\hangindent29mm\global\hangafter-\count10%
\hskip-28.5mm\setbox0\hbox to 28.5mm {\raise-30.5mm\box0\hss}%
\dp0=0mm\ht0=0mm\box0\noindent\textit{\textbf{#1}}}{ %
\par\rmfamily\normalsize}
\makeatother

\begin{document}

\title{An Onboard Earth-Observation Processing Chain on a Dual-DPU CubeSat Module}

\author{%
\begin{tabular}{c@{\hspace{2.2em}}c}
\begin{tabular}[t]{c}
Trong-An Bui\\
Institute of Aerospace and System Engineering\\
National Taipei University of Technology\\
1, Sec. 3, Zhongxiao E. Rd., Taipei 106344, Taiwan\\
trongan93@ntut.edu.tw
\end{tabular}
&
\begin{tabular}[t]{c}
Wei-Ming Chen\\
Department of Electronic Engineering\\
National Taipei University of Technology\\
1, Sec. 3, Zhongxiao E. Rd., Taipei 106344, Taiwan\\
c.weiming.v8@gmail.com
\end{tabular}
\\\noalign{\vskip 0.9em}
\begin{tabular}[t]{c}
Shu-Hung Chou\\
Institute of Aerospace and System Engineering\\
National Taipei University of Technology\\
1, Sec. 3, Zhongxiao E. Rd., Taipei 106344, Taiwan\\
Ethan.20030113@gmail.com
\end{tabular}
&
\begin{tabular}[t]{c}
Fang-Hao Hsu\\
Institute of Aerospace and System Engineering\\
National Taipei University of Technology\\
1, Sec. 3, Zhongxiao E. Rd., Taipei 106344, Taiwan\\
t114AY8033@ntut.edu.tw
\end{tabular}
\\\noalign{\vskip 0.9em}
\begin{tabular}[t]{c}
Tien-Yu Chang\\
Institute of Aerospace and System Engineering\\
National Taipei University of Technology\\
1, Sec. 3, Zhongxiao E. Rd., Taipei 106344, Taiwan\\
pigtnt284@gmail.com
\end{tabular}
&
\begin{tabular}[t]{c}
Hsin-Piao Lin\\
Institute of Aerospace and System Engineering\\
National Taipei University of Technology\\
1, Sec. 3, Zhongxiao E. Rd., Taipei 106344, Taiwan\\
hplin@ntut.edu.tw
\end{tabular}
\\\noalign{\vskip 0.9em}
\begin{tabular}[t]{c}
Yang-Lang Chang\\
Department of Electrical Engineering\\
National Taipei University of Technology\\
1, Sec. 3, Zhongxiao E. Rd., Taipei 106344, Taiwan\\
ylchang@ntut.edu.tw
\end{tabular}
&
\begin{tabular}[t]{c}
Shih-Hsuan Yang\\
Department of Computer Science\\
and Information Engineering\\
National Taipei University of Technology\\
1, Sec. 3, Zhongxiao E. Rd., Taipei 106344, Taiwan\\
shyang@ntut.edu.tw
\end{tabular}
\end{tabular}
\thanks{\footnotesize \copyright~2027 IEEE. Personal use of this material is permitted. Permission from IEEE must be obtained for all other uses, in any current or future media, including reprinting/republishing this material for advertising or promotional purposes, creating new collective works, for resale or redistribution to servers or lists, or reuse of any copyrighted component of this work in other works. This is the authors' accepted version of a paper accepted for the 2027 IEEE Aerospace Conference, Big Sky, MT, USA, March 2027.}
}

\maketitle
\thispagestyle{plain}
\pagestyle{plain}

\begin{abstract}
Neural networks for Earth observation are reported by benchmark accuracy and parameter count, and neither tells whether a model will run on the accelerator a CubeSat carries. This paper reports the deployment of a five-stage onboard processing chain on flight-representative hardware: the processing module of a 1U CubeSat remote-sensing instrument, a Zynq UltraScale+ XCZU4EV device with two physically separate 8-bit-integer (INT8) deep-learning processor unit (DPU) cores and an Arm application processor. The chain is intended for the next CubeSat mission of the authors' institute, planned for launch in February 2028. Its stages are scene screening, detection and multi-object tracking, learned and reference-guided compression, rule-based downlink gating, and restoration of cloud-covered optical imagery guided by a synthetic-aperture-radar (SAR) image that is formed outside the module and supplied to it as an input. All results are measurements on the hardware. Three contributions are made. First, a two-part admission test for fixed-operator accelerators is established: a model is admitted only if it compiles to a single DPU subgraph counted on the device and its device output agrees with the quantizer's bit-level simulation. The second part follows from a fault found in this work, in which a graph that passes every upstream check executes incorrectly on the device; it is traced to an up-sampled tensor with two consumers and removed by a bit-exact workaround. Second, new measurements on the module are reported: two workloads on the two cores each retain at least 98.7\% of their stand-alone throughput, and a complete tracking pipeline reaches a multiple-object tracking accuracy of 74.07 at 1.74 frames/s with the DPU taking one fifth of each frame. Third, a deployment-maturity table and an operator-compatibility matrix record, per stage and per platform, what is measured, compiled only, or cited. The second core provides separation and not speed, and the items still to be characterized before flight are listed.
\end{abstract}

\tableofcontents

\section{Introduction}
A CubeSat remote-sensing instrument images for most of each orbit and is in contact with a ground station for only a few minutes per pass. It can acquire far more than it can send down, so decisions once made on the ground (whether a frame is cloud-covered, whether it contains a target, which tiles deserve the bit budget) increasingly have to be made on board, by neural networks, within a few watts~\cite{nnonboard2024,hwsurvey2025,phisat2_2023,opssat2022}. Such a payload does not run a single network. It screens scenes, detects targets, compresses what it retains, gates what it transmits, and, where an image from a second sensor is available, restores what cloud has obscured. At least two of these functions, a mission model and a data-reduction model, must run at the same time on the same device.

This paper reports such a chain on flight-representative hardware. The device is the processing module of the Liscotech RSI3035C, a 1U CubeSat remote-sensing instrument~\cite{liscotech2025rsi3035c,rsi3000spie2025}: an AMD Zynq UltraScale+ XCZU4EV system-on-module whose programmable logic hosts two DPUCZDX8G deep-learning processor unit (DPU) cores~\cite{pg338} and whose quad-core Arm processor serves as the application processor (APU). The chain is designed for the next CubeSat mission of the Institute of Aerospace and System Engineering at Taipei Tech, planned for launch in February 2028 (Sec.~\ref{sec:mission}). Every result in this paper is a measurement on physical hardware, either this module or a named reference board, and Table~\ref{tab:summary} lists the measurements made on the module.

How an accelerator shares itself between two models is a property of the device. An embedded GPU and a single large DPU time-slice one engine under a software scheduler. Two physically separate DPU cores, each with its own compute engine, interrupt, and data ports, are a different mechanism: the two models do not contend for an engine, although they still share the application processor, the memory, the clock, and the supply. The arrangement is not faster. On the same device one large core outperforms two small ones, and what the second core provides is separation: the measured interference between the two models is small, and a reset of one core leaves the other producing correct outputs. The conditions and limits of that separation are established in~\cite{chen2026taes} and are not re-argued here.

Separation answers whether two models can share the device, not whether either will run on it. Benchmark accuracy, parameter count, and FLOPs do not say whether a model compiles to the accelerator, or whether the whole graph executes there with no part falling back silently to the application processor. The answers depend on the accelerator's operator set, its on-chip buffer geometry, and its host system, and they are found only by taking the model through the toolchain and onto the hardware. This paper reports that exercise for a complete chain, as an integration and measurement study with the following elements.
\begin{itemize}
  \item A two-part admission test for fixed-operator INT8 accelerators: one DPU subgraph counted on the device, and device output within the quantizer's simulated tolerance. The second part is motivated by a device-level fault found in this work, localized to a nearest-neighbour up-sampled tensor with two consumers, with a six-line reproducer and a bit-exact workaround (Sec.~\ref{sec:fault}).
  \item New measurements on the module (Table~\ref{tab:summary}): two pairs of workloads running together on the two cores, a complete tracking pipeline with its accuracy against ground truth, and the per-transform cost and per-patch reconstruction of the learned codec, together with a reference board carrying the same DPU IP.
  \item A deployment-maturity table and an operator-compatibility matrix that record, per stage and per platform, what runs on the DPU, what runs on the Arm cores, and what is only compiled, estimated, or cited.
  \item Two cross-stage lessons: application-processor work bounds end-to-end time in every pipeline measured, and an operator substitution that helps on the accelerator can hurt on the Arm cores.
\end{itemize}
The module is a commercial product, and its design is not part of this work. Dual-model cooperation on one accelerator device is not architecturally new~\cite{hu2025}.

\begin{table}[t]
\centering\renewcommand{\arraystretch}{1.2}
\caption{\textbf{Measurements on the Module Hardware Reported in This Paper}}
\label{tab:summary}
\footnotesize
\begin{tabular}{|>{\raggedright\arraybackslash}p{1.62in}|>{\raggedright\arraybackslash}p{1.02in}|c|}
\hline
 \bfseries Measurement & \bfseries Result & \bfseries Sec.  \\
\hline\hline
Learned codec ($N{=}16$), four transforms, $256^2$ patch, one core & 5.18\,ms$^{a}$ & \ref{sec:compression} \\
Codec ($N{=}64$), end-to-end INT8 reconstruction, eight patches & 32.9\,dB (FP32: 40.2\,dB)$^{a}$ & \ref{sec:compression} \\
Tracking detector, $1024^2$ input, one core & 120.6\,ms & \ref{sec:tracking} \\
Tracking detector, two cores & 15.7 frames/s & \ref{sec:tracking} \\
Complete tracking pipeline, UAVDT M0203 & MOTA 74.07 at 1.74 frames/s & \ref{sec:tracking} \\
Satellite-video detector, six-channel $1024^2$ input, one core & 101.3\,ms; boxes equal to simulation on 326 frames & \ref{sec:tracking} \\
Two workload pairs on the two cores & 98.7--99.1\% of solo throughput & \ref{sec:isolation} \\
Downlink gate, 21 windows of $1280^2$ & 438--459\,ms per window & \ref{sec:gate} \\
Restoration, 100 tiles, PSNR to the cloud-free reference & 28.38\,dB$^{b}$ (cloudy input: 20.22\,dB) & \ref{sec:restoration} \\
Device-level fault, before and after the workaround & 23.82\,dB and 28.38\,dB (simulation: 28.37\,dB) & \ref{sec:fault} \\
\hline
\end{tabular}
\par\smallskip\raggedright\footnotesize
All rows were measured on the module with two B1152 cores at 300\,MHz. MOTA: multiple-object tracking accuracy. $^{a}$~The total, and the gap between the INT8 and FP32 reconstructions, are also reported in~\cite{bui2026jsa}; the per-transform and per-patch values are given here. $^{b}$~The output mean is also reported in~\cite{bui2026craft}.
\end{table}

\section{Mission Context and Platform}
\subsection{Target mission and instrument}
\label{sec:mission}
The chain is designed for the next CubeSat mission of the Institute of Aerospace and System Engineering at Taipei Tech. The mission is in planning, with a launch targeted for February 2028. Its working envelope is a ground-contact window of about 8.7 minutes per pass and native frames of about 37.7\,MB. These are planning values and not sourced requirements: no mission document is yet citable, and the link rate is not fixed.

The instrument considered is the Liscotech RSI3035C, a 1U remote-sensing unit of 500\,g that places the processing module behind a CMV12000 sensor ($4096\times3072$ pixels, 5.5\,$\mu$m pitch) and a 35\,mm f/2.8 lens~\cite{liscotech2025rsi3035c}. One frame at three bytes per pixel is 37.7\,MB, the native frame of the planning envelope. The unit is rated at 12.5\,W on a 5\,V input, and the vendor states 8.5--10.7\,W for continuous imaging without inference. The vendor also reports board-level environmental tests: random vibration at 14.9\,g, vacuum thermal cycling, proton single-event testing at 200\,MeV to 10\,krad, and a Co-60 total ionizing dose of 10\,krad~\cite{liscotech2025rsi3035c}. The datasheet cites no test standard or profile, so these are treated as vendor-reported tests and not as a qualification.

At nadir the ground sampling distance is $hp/f$ for altitude $h$, pixel pitch $p$, and focal length $f$: about 79\,m at an assumed 500\,km, where one frame covers about $322\times241$\,km. At that scale the stages that apply directly are scene screening, compression, and gating on scene content, and a vessel is smaller than a pixel. The detection, tracking, and gating results below are obtained on sub-metre satellite imagery and on aerial video. Their latency and co-execution figures depend on the input size and the compiled model and not on the ground scale, but their accuracy does not carry over to this optic~\cite{chen2026taes}. A longer optic in a larger spacecraft envelope gives a finer scale with the same sensor and processing module.

Within an orbit the chain works between acquisition and contact. Screening and detection run on each window as it is acquired and feed the gate, which decides whether the window is kept for downlink. Kept windows are compressed before the pass, either whole or tile-selectively against a reference. Tracking applies to image sequences, and restoration applies when a SAR image of the same area is on board. The model of any stage can be replaced between passes by uploading a compiled file.

\subsection{Processing module and DPU configurations}
\label{sec:module}
\begin{figure}[t]
\centering
\includegraphics[width=2.0in]{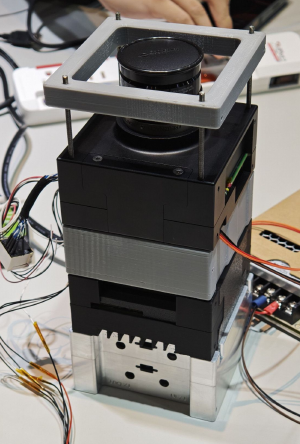}
\caption{Engineering-model payload stack on the bench: the camera unit at the top and the processing module, an XCZU4EV system-on-module on its carrier, in the stack below it.}
\label{fig:platform}
\end{figure}

The processing module, which the vendor designates RSI3000, is an XCZU4EV system-on-module on its carrier (Fig.~\ref{fig:platform}). It has a quad-core Arm Cortex-A53 APU, DPUCZDX8G v4.1 engines in the programmable logic~\cite{pg338}, about 4\,GB of DDR4 that is ECC-capable per the vendor, and 128\,GB of storage~\cite{liscotech2025rsi3035c}. One gigabyte of the DDR4 is reserved as the Linux contiguous-memory-allocator (CMA) pool for the DPUs. The software base is PetaLinux~2022.2 with the Vitis~AI~3.0 runtime~\cite{ug1414}. All measurements run on the module itself through its evaluation breakout, which has the same module and carrier and omits the sensor and lens; the inference inputs are stored images.

Each DPU core is a separate engine with its own scheduler, interrupt, and AXI data ports. The two cores share one register block, the APU with its runtime and driver, the clock, the supply, and the memory subsystem, including the single CMA pool~\cite{chen2026taes}. The separation is therefore of compute and port paths over a shared memory, and the interference that remains is measured and not assumed to be zero (Sec.~\ref{sec:isolation}).

Three DPU configurations were built for the same device: two B1152 cores at 150\,MHz (compiler fingerprint $\ldots$0203), two B1152 cores at 300\,MHz ($\ldots$0403), and one B4096 core at 300\,MHz ($\ldots$0407). Their single-model characterization is in~\cite{chen2026taes}: the single B4096 core is the fastest and most efficient for one model, and the dual-core build is chosen for its second engine. A model compiled for one fingerprint does not load on another. A fourth configuration, two B1600 cores, does not fit the device (Sec.~\ref{sec:buffers}).

A second board, the AMD Kria KV260 Starter Kit (XCZU5EV), carries the vendor's official B4096 overlay at 300\,MHz and has been the subject of prior DPU energy characterization~\cite{tatar2024}. It shares the DPU IP with the module's single-core configuration but differs in host chip, memory, peripherals, and supply rail, and it serves as a reference point and not as a like-for-like comparison.

\subsection{Positioning among onboard accelerators}
\label{sec:positioning}
Table~\ref{tab:positioning} places the module among the device classes a payload designer can choose from, by how each behaves when two models must run at once. Only its last two rows are measured in this work; the others are stated from vendor architecture and the cited literature. The table does not rank the classes: the dual-core row is slower per model than the single large core above it.

\begin{table*}[t]
\centering\renewcommand{\arraystretch}{1.2}
\caption{\textbf{Onboard Accelerator Classes by Two-Model Mechanism}}
\label{tab:positioning}
\footnotesize
\begin{tabular}{|>{\raggedright\arraybackslash}p{0.9in}|>{\raggedright\arraybackslash}p{1.05in}|>{\raggedright\arraybackslash}p{1.3in}|>{\raggedright\arraybackslash}p{1.15in}|>{\raggedright\arraybackslash}p{0.9in}|>{\raggedright\arraybackslash}p{0.6in}|}
\hline
 \bfseries Device class & \bfseries Example & \bfseries Two models share it by & \bfseries Interference bounded by & \bfseries Qualification, as used here & \bfseries Measured here  \\
\hline\hline
Embedded GPU & Jetson Orin NX, GPU & driver time-slicing (streams; multi-process service where supported) & software scheduler & COTS module; not qualified in this work & no; gate timed in~\cite{chen2026taes} \\
Fixed-function engine beside a GPU & Jetson Orin NX, NVDLA v2 (one or two by SKU) & separate engine, shared DRAM & hardware, engine-level; narrow operator set & same module & no \\
Spatial AI-engine array & Versal AI Edge VEK280 (AIE-ML) & compile-time tile partition & hardware, at the partition compiled & evaluation board & compile estimates only \\
Vision processing unit & Myriad~2 on $\Phi$-Sat-1~\cite{cloudscout2020,rapuano2021} & flown with one network at a time & --- & flown & no (literature) \\
Single large DPU & KV260, B4096 at 300\,MHz & runtime time-slicing on one engine & software (runtime); second model adds $+0.12$\,W & development kit & yes, Sec.~\ref{sec:kv260} \\
Two separate DPU cores & RSI3035C module, B1152$\times$2 & separate engines: own interrupt and AXI data ports; shared register block, CMA pool, DDR & hardware, for the engines; ${\ge}98.7\%$ throughput retained under co-execution & vendor-reported vibration, thermal-vacuum, and radiation tests~\cite{liscotech2025rsi3035c}; no standard cited & yes, Sec.~\ref{sec:isolation} \\
\hline
\end{tabular}
\par\smallskip\raggedright\footnotesize
Stated from vendor architecture and cited literature except where the last column says measured.
\end{table*}

\subsection{Related work and concurrent submissions}
\label{sec:related}
Onboard inference for Earth observation has moved from single demonstrations, cloud screening on $\Phi$-Sat-1~\cite{cloudscout2020,rapuano2021} and OPS-SAT~\cite{opssat2022}, to multi-task payloads such as $\Phi$-Sat-2~\cite{phisat2_2023,phisat2multitask2024}. Surveys of the accelerator landscape~\cite{hwsurvey2025,nnonboard2024} and FPGA-versus-VPU benchmarks for orbit~\cite{rapuano2021} establish that deployability, and not benchmark accuracy, is the binding constraint. Energy characterization of the DPU family on the KV260~\cite{tatar2024} is the closest methodological neighbour to the KV260 measurement in Sec.~\ref{sec:kv260}. Dual-model cooperation on one device has been demonstrated~\cite{hu2025}. Ground-sampling-distance effects on detection~\cite{gsddet,scaleeffect2023} bear on the front end of the chain.

Several stages of the chain are the subject of the authors' manuscripts under review or in revision, and the division is as follows. The two-model gate, its fault-injection campaign, its power measurements, and its held-out test are in~\cite{chen2026taes}. The learned codec and the rate-distortion limit of per-tensor INT8 are in~\cite{bui2026jsa}. Reference-guided selective tile compression is in~\cite{bui2026tgrs}. SAR-guided restoration and its deployment on this module, a Versal VEK280, and an Orin NX are in~\cite{bui2026craft}. The tracking method was presented in~\cite{chou2026iceeis}, which does not cover its deployment on the DPU. Results from these works are cited where they are needed and are not reproduced. Every measurement in the tables and figures that is not marked as cited is new to this paper; an estimate is marked \est{}, and a stage not yet executed on the module is marked \tbm{} (to be measured).

\section{Reference Architecture}
\begin{figure*}[t]
\centering
\includegraphics{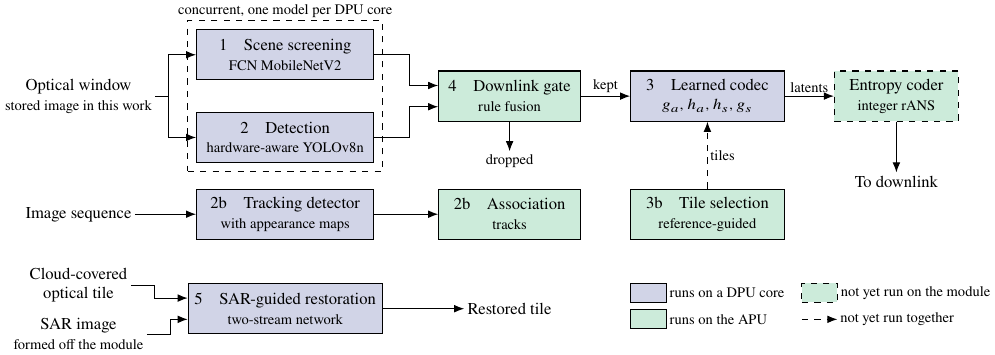}
\caption{The five-stage processing chain on the module. Each block gives the stage and the processor that hosts it; solid outlines are stages measured on the module, and dashed outlines are stages specified or not yet run. The SAR image for stage~5 is formed outside the module and supplied as an input.}
\label{fig:chain}
\end{figure*}

\begin{figure}[t]
\centering
\includegraphics{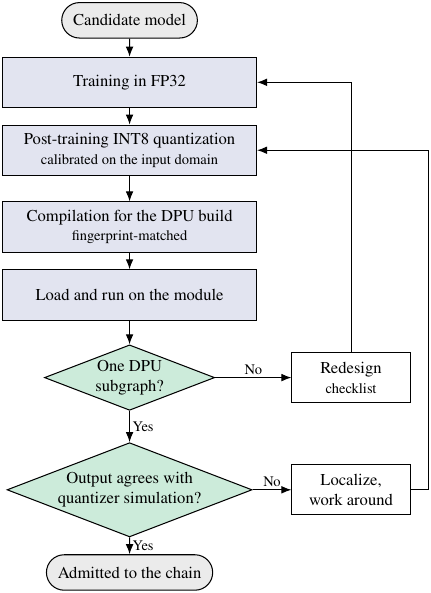}
\caption{Ground flow and the two-part admission test applied to every model of the chain.}
\label{fig:admission}
\end{figure}

The architecture has three layers. The ground flow (Fig.~\ref{fig:admission}) determines which models may fly, the onboard runtime (Fig.~\ref{fig:chain}) how they execute, and the entropy path how their output leaves the spacecraft.

\subsection{Ground flow and admission criterion}
\label{sec:groundflow}
Every model follows the same path. It is trained in FP32 in its native framework, quantized post-training to INT8 with \texttt{vai\_q\_pytorch} on a calibration set drawn from the deployment input domain, and compiled with \texttt{vai\_c\_xir} against the \texttt{arch.json} of the target DPU configuration. Quantization-aware training was also run for the detector and did not improve on post-training quantization~\cite{chen2026taes}.

Admission is decided on the device, in two parts (Fig.~\ref{fig:admission}). The first part is that the compiled graph consists of exactly one DPU subgraph, verified by loading it on the module and counting. It was established for the detector in~\cite{chen2026taes}, where the Vitis~AI Inspector reported no unsupported operator for a detector variant that the compiler then split into eleven DPU subgraphs. The codec exposed the complementary failure~\cite{bui2026jsa}: an operator that compiles and runs correctly, but on the APU, with no Inspector warning. One test, counting the DPU subgraphs on the device, catches both the split graph and the silent fallback. The second part was added in this work. While the restoration network of~\cite{bui2026craft} was being deployed, a graph was found that compiles to one subgraph, agrees with the quantizer's bit-level simulation, and still executes wrongly on the device (Sec.~\ref{sec:fault}). The device output must therefore also lie within the quantizer's simulated tolerance. Both parts are applied to every stage of the chain.

\subsection{Onboard runtime}
\label{sec:runtime}
The runtime takes one window at the pixel grid at which it is delivered to the module, with no onboard resampling and no tiling of the input, and presents it to both cores at once. The scene classifier is a fully convolutional variant of MobileNetV2~\cite{mobilenetv2} whose final fully connected layer is re-expressed as a $1{\times}1$ convolution, so that it accepts any input size the CMA pool can hold and returns a class map~\cite{chen2026taes}. The detector is a hardware-aware YOLOv8n~\cite{yolov8} restructured for INT8 DPU execution (Sec.~\ref{sec:checklist}). The two models run one per core, and their outputs are fused on the APU by rule logic into a downlink or drop decision.

Retasking reduces to a file operation. Loading a compiled model takes about 266\,ms on average (186\,ms for the classifier, 303--308\,ms for the detectors)~\cite{chen2026taes}. The payload can therefore change what it looks for between passes without a reboot or a bitstream reload.

Each model has its own engine, so neither waits for the other's inference. What the two cores share is stated in Sec.~\ref{sec:module}, and the interference that results is measured in Sec.~\ref{sec:isolation}.

\subsection{Deterministic integer entropy path}
\label{sec:entropy}
A hyperprior codec is not one feed-forward graph. The analysis transform $g_a$ produces the latent $y$, the hyper-analysis $h_a$ produces $z$, and the hyper-synthesis $h_s$ recovers the entropy parameters of $y$ only after $z$ has been coded and decoded. Control returns to the host between transforms, so each transform is compiled separately: four \texttt{xmodel}s, each a single DPU subgraph, with the range coder between them on the APU~\cite{bui2026jsa}. The chain adds one requirement, that the coder give the same result in flight and on the ground. It is therefore specified as integer rANS with fixed cumulative-distribution tables, so that encoder and decoder agree bit for bit without floating-point state on either side. It is the one stage whose place on the APU is the design and not a fallback, and it has not yet been executed on the module.

\section{Five Applications and Deployment Maturity}
Table~\ref{tab:maturity} records, per stage and per platform, what has been executed. \emph{Measured} means executed on that hardware with a recorded latency; \emph{specified} means designed for the APU and not yet executed; \emph{proxy}\est{} means that only a compiler estimate for a proxy network exists; \emph{not run}\tbm{} means the hardware is available but the stage has not been executed on it. A footnoted entry is cited from the paper named.

\subsection{Scene screening}
The fully convolutional MobileNetV2 classifies $224^2$ tiles into three scene classes (cloud, land, ocean) on the module; its derivation, latency, and accuracy are reported in~\cite{chen2026taes}. In native mode it classifies a whole window and returns a class map (Sec.~\ref{sec:runtime}). Its role in the chain is routing: it decides which detector, if any, a region needs.

\subsection{Detection and multi-object tracking}
\label{sec:tracking}
The hardware-aware YOLOv8n detects ships and land targets (aircraft, vehicles, tanks, bridges) on a $640^2$ letterboxed input at a DPU device latency of about 38\,ms on one B1152 core at 300\,MHz. Its redesign, training data, and accuracy are reported in~\cite{chen2026taes}.

Multi-object tracking is an association step on the APU over successive detector outputs. The method is that of~\cite{chou2026iceeis}: the detector emits three-scale appearance feature maps beside its detection tensors in the same pass, and a 64-dimensional embedding is pooled per box from them, so no separate re-identification network is deployed. On the module the detector pass runs on the DPU and the pooling on the APU. That paper evaluates the method in floating point on a GPU; its deployment on the DPU and the measurements in this paragraph and the next are not part of it. A quantized graph of the detector ($1024^2$ letterbox input; box, class, and embedding channels packed into three heads) was compiled for this module's B1152 fingerprint with xcompiler 3.0.0. The result is one DPU subgraph of 271 operators with only the three output dequantizations on the APU. It executes in 120.6\,ms per frame on one core (60 iterations, $p_{99}$ 120.9\,ms), and two runners on the two cores deliver 15.7 frames/s, $1.89\times$ one runner.

The complete pipeline was then run on the module in this configuration, with the runtime code written for the KV260 reference board unmodified and only the compiled model exchanged. The input was UAVDT~\cite{uavdt2018} sequence M0203 (1{,}007 frames of $1024\times540$ with identity ground truth) at the code's default thresholds (detection 0.05, track initiation 0.60). The module produced MOTA 74.07 and MOTP 88.18 with 7 identity switches, 893 false positives, and 557 misses on 5{,}619 ground-truth boxes. The same checkpoint and code on the KV260 gave MOTA 74.18 with 887 false positives and otherwise identical counts. The six additional false positives are attributable to the fingerprint-specific recompilation. End to end, the module processed the sequence at 1.74 frames/s with image decode included, against 1.8 frames/s on the KV260. Of the 575\,ms of wall time per frame, the DPU pass takes 120.6\,ms, about one fifth; the Arm-side work of the detector stage (letterbox, box decoding, embedding pooling) takes about 400\,ms and the association 30.4\,ms (Fig.~\ref{fig:results}(c)). With this run, every DPU-hosted stage of the chain has executed on the module. The accuracy figure rests on one sequence.

\begin{figure}[t]
\centering
\includegraphics[width=3.35in]{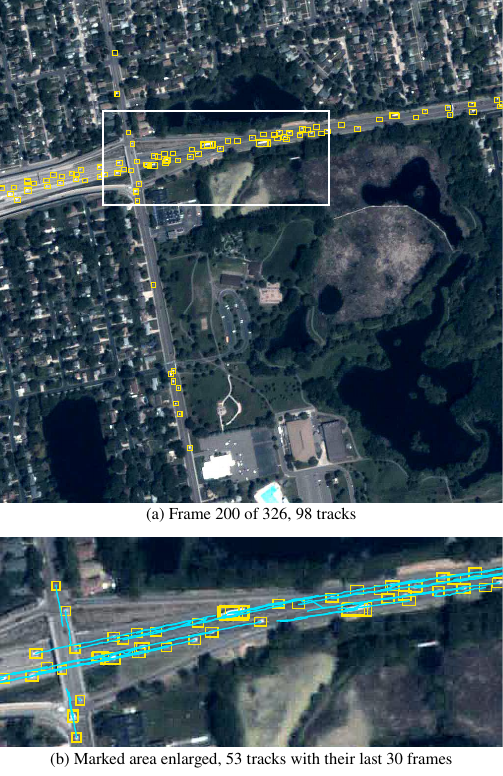}
\caption{Vehicles in satellite video, detected by the module's DPU. (a)~Frame 200 of validation sequence 010 of the VISO benchmark ($1024^2$ pixels, Jilin-1 video) with the 98 tracks formed offline from the module's detections. (b)~The marked area enlarged, with the path of each track over the preceding 30 frames.}
\label{fig:satvideo}
\end{figure}

UAVDT is an aerial benchmark and stands in here for satellite video, which this instrument does not provide. In satellite video a vehicle covers only a few pixels, and the tracking detector above, trained on aerial imagery, has not been evaluated at that scale. A detector built for it, which stacks grayscale images of earlier frames onto the current frame as additional input channels, is the subject of a separate manuscript by two of the authors~\cite{chou2026mtgs}, which reports its accuracy. For this paper its quantized graph was compiled for the module's B1152 fingerprint with xcompiler 3.0.0, which gives one DPU subgraph of 302 operators with a six-channel $1024^2$ input, and was run on the module over the 326 frames of validation sequence 010 of the VISO benchmark of Jilin-1 satellite video~\cite{yin2022viso}. The DPU pass takes 101.3\,ms per frame on one core ($p_{99}$ 102.4\,ms over two passes), and the preparation of the six-channel INT8 input on the APU takes 41\,ms. The 41{,}718 boxes decoded from the module's outputs are identical on all 326 frames to those decoded from the quantizer's simulation of the same graph, and the two passes gave identical outputs. Fig.~\ref{fig:satvideo} shows one frame with the tracks formed from these detections, in which the tracked vehicles measure about 8 by 5 pixels. Box decoding and association were run offline on the stored outputs with the code of~\cite{chou2026mtgs}, and not on the module's APU.

\begin{figure}[t]
\centering
\includegraphics[width=3.35in]{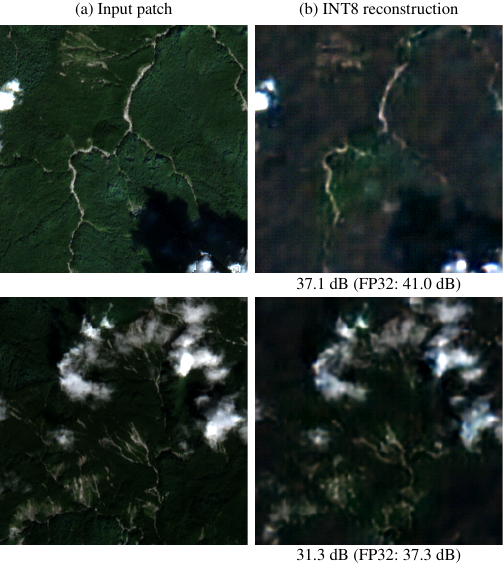}
\caption{Learned codec on the module ($N{=}64$ variant): (a)~input patches and (b)~their end-to-end INT8 reconstructions through the four DPU transforms, with PSNR against the input. Shown are the land patch with the highest INT8 PSNR and a partly clouded patch; over all eight test patches the INT8 PSNR ranges from 14.2 to 44.1\,dB (mean 32.9\,dB). Each row is displayed with one contrast stretch.}
\label{fig:codec}
\end{figure}

\subsection{Learned and reference-guided compression}
\label{sec:compression}
The learned codec is the mean--scale hyperprior ($N{=}16$, $M{=}192$, $\lambda{=}0.0324$) of~\cite{bui2026jsa}, which also reports its redesign for the DPU and the total time of its four transforms on this module, 5.18\,ms per $256^2$ patch on one B1152 core at 300\,MHz. Table~\ref{tab:codec} adds the division of that time among the four single-subgraph \texttt{xmodel}s and the fidelity of each to FP32: the per-transform Pearson correlation of INT8 output against the FP32 reference lies between 0.95 and 0.99. An end-to-end INT8 reconstruction was also run on the module with the wider $N{=}64$ variant of the same codec, through the four transforms in sequence with the latents rounded on the APU and no entropy coding, on the eight $256^2$ test patches of~\cite{bui2026jsa} (Fig.~\ref{fig:codec}). Over the eight patches the INT8 reconstruction averages 32.9\,dB PSNR against the input, 7.3\,dB below the FP32 reconstruction of the same codec (40.2\,dB). The same gap is reported for this width in~\cite{bui2026jsa}; the per-patch values and the reconstructed images are given here. The gap is smallest on dark land patches (1.9\,dB) and largest on patches dominated by bright cloud, where per-tensor INT8 saturates the analysis transform; this rate-distortion effect is analysed in~\cite{bui2026jsa}. No rate is given, because the entropy coder has not been run (Sec.~\ref{sec:entropy}).

\begin{table*}[t]
\centering\renewcommand{\arraystretch}{1.2}
\caption{\textbf{Deployment Maturity per Stage and Platform}}
\label{tab:maturity}
\scriptsize\setlength{\tabcolsep}{3pt}
\begin{tabular}{|l|l|c|c|c|c|}
\hline
 \bfseries Stage & \bfseries Runs on & \bfseries Module & \bfseries KV260 & \bfseries VEK280 & \bfseries Orin NX \\
 & & \bfseries (XCZU4EV) & \bfseries (XCZU5EV) & \bfseries (Versal Gen1) & \bfseries (Jetson)  \\
\hline\hline
Scene screening (FCN MobileNetV2) & DPU & measured & measured & proxy\est & measured$^{j}$ \\
Detection (HW-aware YOLOv8n)      & DPU & measured & measured & proxy\est & measured$^{j}$ \\
Multi-object tracking             & APU + DPU & measured (1 seq.) & measured & --- & not run\tbm \\
Learned codec, 4 transforms       & DPU & measured & not run\tbm & --- & not run\tbm \\
Entropy coder (rANS)              & APU & specified & --- & --- & --- \\
Reference-guided tile selection   & APU (CPU chain) & measured$^{t}$ & --- & measured$^{t}$ & measured$^{t}$ \\
\quad with DPU codec transforms    & APU + DPU & not run\tbm & --- & --- & --- \\
Downlink gate (fusion + rule)     & APU & measured & --- & --- & measured$^{j}$ \\
SAR-guided restoration            & DPU & measured$^{c}$ & --- & measured$^{c}$ & measured$^{c}$ \\
\hline
Energy measured                   &     & yes$^{j}$ & yes & stages 3b, 5 only$^{t,c}$ & gate$^{j}$; stages 3b, 5$^{t,c}$ \\
Physical board available          &     & yes & yes & yes; unused for 1, 2, 4 & yes \\
\hline
\end{tabular}
\par\smallskip\raggedright\footnotesize
Measured = executed on that hardware with a recorded latency. Stages 1--4 were measured on the module and stages 1--2 on the KV260 by this work; the tracking pipeline was measured on one sequence on the module and, with the same checkpoint and code, on the KV260 (Sec.~\ref{sec:tracking}). Footnoted entries are cited: $^{t}$~\cite{bui2026tgrs}; $^{c}$~\cite{bui2026craft}; $^{j}$~\cite{chen2026taes}, where the Orin NX entries are parts of one gate pipeline timed with TensorRT.
\end{table*}

\begin{table}[t]
\centering\renewcommand{\arraystretch}{1.2}
\caption{\textbf{Learned Codec on the Module: Per-Transform INT8 Latency and Fidelity}}
\label{tab:codec}
\footnotesize
\begin{tabular}{|l|c|c|c|c|}
\hline
 \bfseries Transform & \bfseries Subgr. & \bfseries ms & \bfseries Pearson $r$ & \bfseries $\max|\cdot|$  \\
\hline\hline
$g_a$ (analysis)       & 1 & 1.448 & 0.984 & 26.3 \\
$h_a$ (hyper-analysis) & 1 & 0.225 & 0.967 & 3.40 \\
$h_s$ (hyper-synthesis)& 1 & 1.038 & 0.988 & 15.8 \\
$g_s$ (synthesis)      & 1 & 2.465 & 0.952 & 0.084 \\
\hline
Total                  & 4 & 5.18  & --- & --- \\
\hline
\end{tabular}
\par\smallskip\raggedright\footnotesize
One B1152 core at 300\,MHz, $256^2$ patch, $N{=}16$. Each transform compiles to one DPU subgraph. The total is also reported in~\cite{bui2026jsa}.
\end{table}

Reference-guided selective tile compression, which spends the bit budget on the tiles that differ from a reference, is the second compression mode~\cite{bui2026tgrs}. That chain has run end to end as a CPU-only C++ release on this module's four A53 cores (2.0\,s for the selective product against 7.3\,s for the full frame on the representative case), on a VEK280, and on an Orin NX~\cite{bui2026tgrs}. Its codec has the architecture and $\lambda$ of Table~\ref{tab:codec} from a different checkpoint, and its transforms stay on the processor by design. The selective chain has therefore not been run together with the DPU transforms of Table~\ref{tab:codec}; that path is marked \tbm{} in Table~\ref{tab:maturity}.

\subsection{Rule-based downlink gating}
\label{sec:gate}
The gate fuses the classifier's scene map and the detector's boxes into a downlink or drop decision per window. Its rule, its threshold study, and its accuracy are reported in~\cite{chen2026taes}. In this paper it is one stage of the chain, and it was run here on the 21 development windows of that work, centre-cropped to $1280^2$ (sub-metre Maxar Open Data imagery~\cite{maxaropen}), with the two models concurrent on the two cores and a window kept when its scene is ocean and at least one ship is detected. Four windows were kept, all ocean scenes with one to eight detections. Seventeen were dropped: nine classified as cloud, five as land, including three harbour windows in which 6--18 ships were detected and the scene rule withheld the downlink, and three as ocean with no detection. Wall time was 438--459\,ms per window, Arm-side pre- and post-processing included. These runs time the two-model pipeline on the hardware and are not an accuracy test. On 150 held-out windows with the threshold frozen, the gate kept 11 of 21 ship-bearing windows and downlinked 18 of 129 ship-free ones~\cite{chen2026taes}. It is therefore a workload that exercises the platform and not yet a validated screening function.

\subsection{SAR-guided restoration}
\label{sec:restoration}
The fifth application restores cloud-contaminated optical imagery with the help of a co-registered synthetic-aperture-radar (SAR) image of the same area~\cite{bui2026craft}. The SAR image is an input to the network. It is formed and co-registered outside the module and delivered to it as data; no SAR image formation runs on the accelerator. In this paper both inputs are tiles of the SEN12MS-CR dataset~\cite{sen12mscr2021}, Sentinel-2 optical and Sentinel-1 SAR. The instrument of Sec.~\ref{sec:mission} is optical, and the route by which a SAR product would reach the spacecraft is a mission-level matter outside the scope of this paper.

\begin{figure*}[t]
\centering
\includegraphics[width=6.9in]{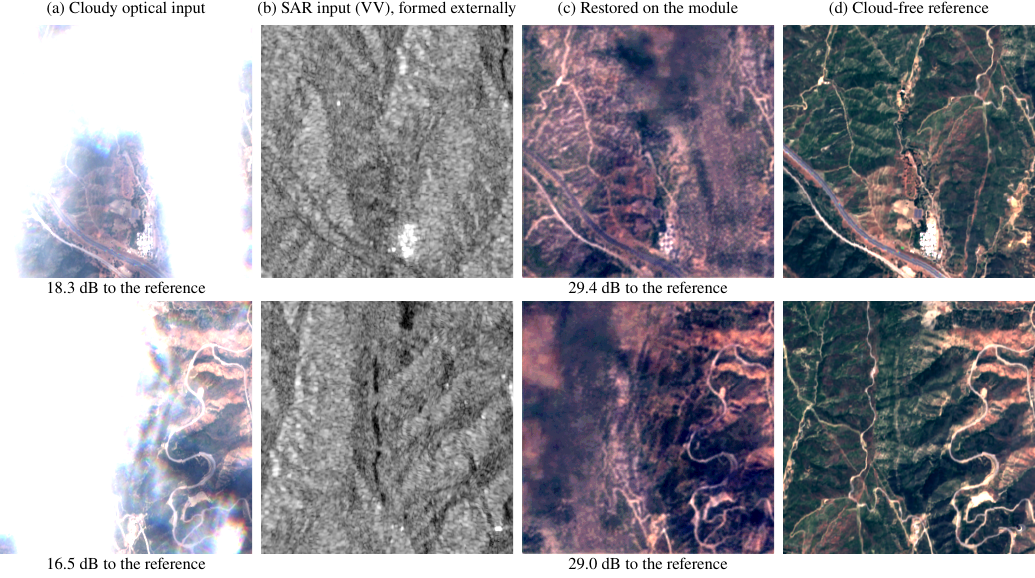}
\caption{SAR-guided restoration on the module's DPU, two of the 100 validation tiles (Sentinel-2 and Sentinel-1 tiles of SEN12MS-CR): cloudy optical input, co-registered SAR input, module output, and cloud-free reference, with PSNR to the reference over all 13 bands. The two tiles were selected by eye among the partly clouded tiles with the largest gain; the 100-tile means are 20.22\,dB for the input and 28.38\,dB for the output. Outputs are from the graph with the workaround of Sec.~\ref{sec:fault}.}
\label{fig:restoration}
\end{figure*}

The network has two streams: optical and SAR encoders, fusion at the deepest scale, and gated SAR skips into the decoder. Its deployment on this module's DPU is reported in~\cite{bui2026craft}. The INT8 network compiles to a single DPU subgraph for the module's fingerprint with only the output dequantization on the APU, executes at 151.5\,ms per $256^2$ tile on one core, and costs 0.34\,dB against its FP32 reference. On the 100 validation tiles of that run the module output averages 28.38\,dB PSNR against the cloud-free reference over all 13 bands. The following figures are not in that manuscript and were taken for this paper from the record and the stored outputs of the same run. With both cores the module delivered 12.9 tiles/s. The cloudy inputs of the same tiles average 20.22\,dB, and the output is closer to the reference than the input on 94 of the 100 tiles (Fig.~\ref{fig:restoration}). The six exceptions are lightly clouded tiles whose inputs already lie 25.5--30.1\,dB from the reference; on them the output is 0.2--0.7\,dB further away. The same network was measured on a Versal VEK280 and an Orin NX in~\cite{bui2026craft}.

\section{Lightweighting Checklist and Operator Compatibility}
\subsection{Four-step lightweighting checklist}
\label{sec:checklist}
Making the detector compile to a single DPU subgraph required four kinds of intervention~\cite{chen2026taes}. The codec, taken through the same flow~\cite{bui2026jsa}, required the same four, applied to entirely different operators. Neither paper states the correspondence, and it is the basis of the checklist.
\begin{enumerate}
  \item Activation substitution. The DPU supports one leaky slope, $26/256$. The detector's SiLU became LeakyReLU at that slope~\cite{chen2026taes}, and so did the codec's six GDN/IGDN normalizations, whose root and reciprocal the operator set cannot express~\cite{bui2026jsa}.
  \item Operator restructuring. The detector's C2f block was rewritten as dual convolutions and its SPPF unrolled~\cite{chen2026taes}. The codec's \texttt{Conv2d}+\texttt{PixelShuffle} up-sampler became an even-kernel transposed convolution, which removes the silent APU fallback of Sec.~\ref{sec:groundflow}~\cite{bui2026jsa}.
  \item Deployment-graph cut. The detector's head is cut at the deploy boundary, with box decoding and non-maximum suppression moved to the APU~\cite{chen2026taes}. The codec is cut at its entropy-coding boundaries into four graphs (Sec.~\ref{sec:entropy}).
  \item Quantization-domain alignment. The detector is calibrated on a class-balanced random sample of real imagery~\cite{chen2026taes}. The codec's inner transforms do not see images, so each is calibrated on its own input domain, with heavy-tailed latents clipped at a robust percentile~\cite{bui2026jsa}.
\end{enumerate}
Two networks with no operators in common met the same hardware constants, which indicates that the checklist describes the accelerator and not the model. The restoration network required the second and fourth interventions again~\cite{bui2026craft}: an attention gate rewritten as concatenation and convolution, and an up-sampler rewritten as a transposed convolution. It also added a device-level case for which the checklist had no step (Sec.~\ref{sec:fault}).

\subsection{Compile study of the on-chip buffer limits}
\label{sec:buffers}
The DPUCZDX8G family shares one on-chip buffer geometry, 2{,}048 entries each for weights and feature maps, identical from B512 to B4096. The consequence is a rule that the Inspector does not report but the partition pass enforces: at the network's first global pooling, the feature-map side length must be at most 128, or that layer is ejected to the APU. The rule was derived from the constraint expression and checked against three families with different pooling positions; the derived input limits (128 for a stride-32 head, 256 for EfficientNet's early squeeze-excite, 1{,}024 for MobileNetV3's) matched the compiler's behaviour in every case. Ten mainstream edge CNNs scanned against the parameter buffer produced no hits, because a depthwise convolution counts its input channels as one. A larger input therefore does not degrade performance gracefully on this accelerator; layers leave the accelerator instead.

The same on-chip memory sets the configuration ceiling. Two B1600 cores do not fit the XCZU4EV: block RAM reaches 123.4\% and URAM 100\% with DSP at only 62\%, and the placer never runs. Two B1152 cores fit only with the DPU's low-RAM-usage option. The dual-B1152 configuration is thus a memory-bound constraint of this device and not a preference.

\subsection{Operator compatibility matrix}
\label{sec:matrix}
Table~\ref{tab:matrix} consolidates the compile evidence across the networks taken through the flow, and its last column names the paper that first reported each row. Most rows originate in the cited papers; the consolidation, the buffer rows, the fault row, and the compile evidence for the tracking rows are contributed here. For the tracking detector of~\cite{chou2026iceeis}, the artefact compiled for the KV260 was read with the toolchain's graph reader: one DPU subgraph of 256 operators with six outputs (three detection tensors and three 64-channel appearance maps) and only the output dequantizations on the APU. The graph recompiled for the module in Sec.~\ref{sec:tracking} packs the same information into three 129-channel tensors, hence its 271 operators.

\begin{table*}[t]
\centering\renewcommand{\arraystretch}{1.2}
\caption{\textbf{Operator Compatibility on DPUCZDX8G (Vitis AI 3.0)}}
\label{tab:matrix}
\scriptsize\setlength{\tabcolsep}{2.5pt}
\begin{tabular}{|l|l|l|l|l|l|l|}
\hline
 \bfseries Building block & \bfseries Found in & \bfseries DPU native? & \bfseries Failure mode & \bfseries Substitution & \bfseries Runs on & \bfseries Source  \\
\hline\hline
SiLU / Swish              & detector       & no  & loud  & LeakyReLU$(26/256)$ & DPU & \cite{chen2026taes} \\
GDN / IGDN                & codec          & no  & loud (\texttt{rsqrt}) & LeakyReLU$(26/256)$ & DPU & \cite{bui2026jsa} \\
PixelShuffle              & codec          & no  & \textbf{silent} & even-kernel ConvT2d & DPU & \cite{bui2026jsa} \\
C2f / SPPF (as written)   & detector       & partial & multi-subgraph & dual-conv / unrolled & DPU & \cite{chen2026taes} \\
Global pool, fmap side $>128$ & any        & no  & loud (partition) & smaller input / move pool & APU & this work (Sec.~\ref{sec:buffers}) \\
Depthwise conv            & classifier     & yes & --- & --- & DPU & this work (Sec.~\ref{sec:buffers}) \\
Residual add (in-place)   & detector       & no  & multi-subgraph & functional add & DPU & \cite{chen2026taes} \\
Serial rANS coder         & codec          & no  & n/a (sequential) & none; by design & APU & \cite{bui2026jsa} \\
Appearance proj.\ branches (conv) & tracking & yes & 1 subgraph (KV260, module) & --- & DPU & this work \\
ROI-pooled 64-d embedding  & tracking & no  & n/a: APU by design & reads detector's DPU outputs & APU & this work \\
Multiplicative skip gate  & restoration    & no  & avoided & concat + conv & DPU & \cite{bui2026craft} \\
Nearest up-sampling, 2 consumers & restoration & compiles & \textbf{wrong} (xcompiler 3.0.0) & depthwise ConvT2d, unit wts & DPU & this work (Sec.~\ref{sec:fault}) \\
\hline
\end{tabular}
\par\smallskip\raggedright\footnotesize
\emph{Silent} fallback means the graph compiles and runs correctly with the operator on the APU and no Inspector warning; \emph{loud} means export fails; \emph{wrong} means the graph compiles to one DPU subgraph and matches the quantizer's simulation, yet executes incorrectly on the device. The Source column names the paper that first reported the compile evidence for that row.
\end{table*}

\subsection{Target-dependent direction of operator substitution}
\label{sec:reversal}
One finding runs counter to the rest of the matrix. On the DPU path, replacing a library operator with a simpler hand-built one is what admits the model. On the Arm cores, replacing a tuned library operator in the same way is detrimental: an equivalent NumPy indexing kernel in place of the OpenCV resize is $5.9\times$ slower (0.62\,ms to 3.66\,ms), and a NumPy loop in place of \texttt{cv2.dnn.NMSBoxes} is about $11.5\times$ slower (0.18\,ms to 2.07\,ms). The Arm-side substitution that did help removed floating-point arithmetic and not a library kernel: a 256-entry lookup table in place of the classifier's normalize-and-quantize chain is $3.86\times$ faster on a $224^2$ tile (13.9\,ms to 3.6\,ms) and bit-identical. The same pre-processing change is adopted in~\cite{chen2026taes}. On a fixed-operator accelerator the simpler operator is the one that compiles; on a general-purpose core with a tuned library it is the one that stalls. A lightweighting checklist written for one target misleads on the other.

\subsection{A device-level fault beyond the single-subgraph test}
\label{sec:fault}
The restoration network passed every check upstream of the device. The Inspector reported full support, the compiler produced a single DPU subgraph for the module's fingerprint, and the quantizer's bit-level simulation of the compiled graph scored 28.37\,dB against a 28.73\,dB FP32 reference, an INT8 cost of 0.36\,dB. On the device it scored 23.82\,dB, and its output lay 28.6\,dB from the simulation that should have matched it. The quantized graph was correct and its execution was not.

The fault was localized by measurement. The board and the simulation disagreed even on an all-zero input, which placed the divergence in a bias or activation path. Micro-models of every operator class in the graph matched the simulator bit-exactly across kernel sizes, channel counts, and spatial sizes. Probing the compiled graph tensor by tensor showed every value exact through the deepest encoder point and the first corruption at the output of the first decoder up-sampling: the $1{\times}1$ convolution feeding it was exact, and the up-sampled tensor was 1\% exact. Truncating the network at that tensor gave 100\% agreement. The up-sampled tensor was correct until it acquired a second consumer.

A six-line graph reproduces the fault: $x = \mathrm{up}(f)$; $y = \mathrm{conv}(\mathrm{relu}(\mathrm{conv}(x)))$; $\mathrm{out} = \mathrm{conv}(y + x)$. With the nearest-neighbour up-sampled tensor $x$ consumed by both the convolution and the element-wise addition, the device output is 1\% exact against the simulator; with a single consumer it is exact. The behaviour is consistent with a buffer-lifetime error in the schedule compiled by xcompiler 3.0.0 for DPUCZDX8G, in which the tensor is released after its first consumer and read again by the fused addition. This is the consistent explanation and not a confirmed root cause in the vendor's code. The pattern is the ordinary residual block after an up-sampling, and the restoration network contains it three times.

Two workarounds are bit-exact on the device. The one adopted replaces each affected up-sampling by a depthwise transposed convolution with unit weights, stride equal to the scale factor, and groups equal to the channel count. It is mathematically identical to nearest-neighbour up-sampling, so the FP32 model is unchanged. It must be written as an \texttt{nn.Module}; the functional form is traced by the quantizer as generic operators and falls back to the APU. With it, the device agrees with the simulation to 51.1\,dB, 91.7\% of INT8 output values lie within one LSB, and the network scores 28.38\,dB on the device against the 28.73\,dB FP32 reference (the 0.34\,dB cost of Sec.~\ref{sec:restoration}, 0.35\,dB on the rounded values). The alternative, a separate up-sampling operator for the residual path, is equally exact and costs one more operator.

A single DPU subgraph is therefore necessary and not sufficient. The compiled graph has to be run on the device and compared at bit level against the quantizer's simulation on the same inputs, because a 4.9\,dB loss resembles quantization error and has a different origin. Nothing upstream of the device reports this class of fault.

\section{Measurements}
Latency is the DPU device time reported by the runtime, cross-checked against wall-clock throughput; Fig.~\ref{fig:results}(a) collects the per-model device times measured in this paper. Power on the KV260 was read by hand from a PROVA 11 clamp meter on its 12.0\,V supply, under a saturating load that runs the model back to back for 120--180\,s and counts inferences. Module power figures are those of~\cite{chen2026taes}. The KV260 has a 12\,V-to-5\,V conversion stage and more peripherals than the module, so absolute power is not comparable between the two boards, and the increment over idle is the closer quantity.

\subsection{The KV260 reference board}
\label{sec:kv260}
The KV260's official B4096 overlay at 300\,MHz ran the detector at 68.7 inferences/s over 180\,s, a period of 14.5\,ms. Power rose from 9.30\,W idle to 13.28\,W under single-model saturation and to 13.40\,W with the classifier and detector both loaded. The second model adds only 0.12\,W, which is the expected signature of one engine time-slicing two workloads and not of a second engine powering up. Efficiency is 5.17\,FPS/W, or 193\,mJ per inference, on the 12\,V rail.

With the same DPU IP, clock, and model, the module's B4096 build saturates at 52.8\,FPS, a period of 18.9\,ms, and draws 12.38\,W against 6.69\,W idle~\cite{chen2026taes}. Its period is about 30\% longer than the KV260's, and its increment over idle is larger (5.69 against 3.98\,W). The two overlays have different fingerprints, so their DPU option sets differ. Whether the KV260 overlay uses a higher RAM setting, whether the DDR bandwidth differs, and how much the 12\,V regulator contributes are unverified, and the gap is listed as an open question.

\subsection{Co-execution on the two cores}
\label{sec:isolation}
\begin{figure*}[t]
\centering
\includegraphics[width=6.6in]{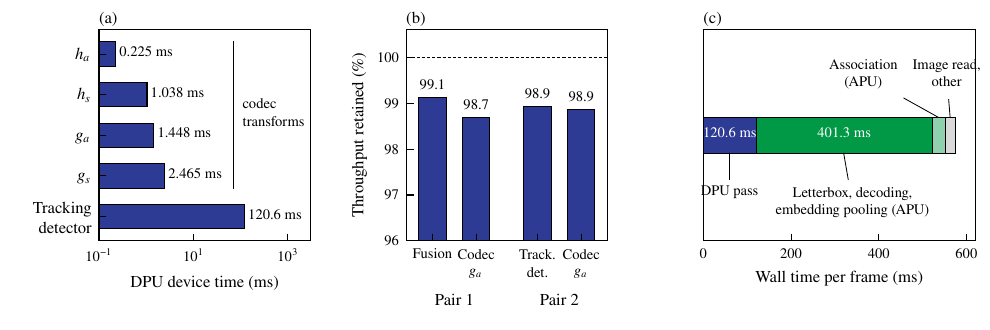}
\caption{Measurements made on the module. (a)~DPU device time per compiled model on one B1152 core at 300\,MHz. (b)~Throughput each tenant retains while the other core runs the second tenant. (c)~One frame of the tracking pipeline: the DPU pass is about one fifth of wall time. Blue marks work on a DPU core and green work on the APU.}
\label{fig:results}
\end{figure*}

Co-execution was tested with the two most different workloads in the chain. On the two B1152 cores at 300\,MHz, one Linux user ran the classifier-plus-detector fusion pipeline pinned to core 0 while a second user ran the codec's analysis transform $g_a$ pinned to core 1, for 20\,s with overlapping timestamps; every inference was confirmed to have executed on its assigned core. The second pair repeats the test with the tracking detector of Sec.~\ref{sec:tracking} beside $g_a$, as two runners in two threads of one process with core placement left to the runtime. Each tenant retained between 98.7\% and 99.1\% of its solo throughput (Table~\ref{tab:isolation}, Fig.~\ref{fig:results}(b)). For the classifier and detector on a tiled strip, a mutual slowdown of 2.4--4.5\% is reported in~\cite{chen2026taes}. The interference therefore depends on the workload pair, and it is bounded here only for the pairs measured.

\begin{table}[t]
\centering\renewcommand{\arraystretch}{1.2}
\caption{\textbf{Two-Tenant Throughput Under Co-Execution}}
\label{tab:isolation}
\footnotesize
\begin{tabular}{|l|l|c|c|c|}
\hline
 \bfseries Tenant & \bfseries Workload & \bfseries Solo & \bfseries Conc. & \bfseries Retained  \\
\hline\hline
u0 / core 0 & cls+det fusion & 8.00 & 7.93 & 99.1\% \\
u1 / core 1 & codec $g_a$    & 167.0 & 164.8 & 98.7\% \\
\hline
thread A & tracking detector & 8.29 & 8.20 & 98.9\% \\
thread B & codec $g_a$       & 172.5 & 170.5 & 98.9\% \\
\hline
\end{tabular}
\par\smallskip\raggedright\footnotesize
Two tenants, two cores, 20\,s concurrent; throughput is runner inferences/s including host I/O, not DPU device time. First pair: detection-plus-classification fusion on core 0, learned-codec analysis transform on core 1, separate Linux users. Second pair: tracking detector ($1024^2$) beside the analysis transform of the $N{=}64$ codec variant, two runners in two threads of one process, core placement by the runtime. Throughput in FPS.
\end{table}

\subsection{Cross-platform consolidation}
\label{sec:crossplatform}
Table~\ref{tab:maturity} gives the evidence status of every cell. The module is measured by this work for stages 1--4 and the KV260 for stages 1--2. For the Versal AI Edge VEK280, stages 1, 2, and 4 have compile-time estimates only (for example, a ResNet-50 compiled for a reduced two-column AIE array is estimated by the compiler at 2.50\,ms), and none of them has been run on a board. The restoration network has been measured on it at 72.1\,ms per $256^2$ tile~\cite{bui2026craft}, and so has the CPU-only reference-guided chain~\cite{bui2026tgrs}. On the Jetson Orin NX, the restoration network runs as a TensorRT INT8 engine at 19.0\,ms per tile~\cite{bui2026craft}, the reference-guided chain has run on its processor~\cite{bui2026tgrs}, and the classifier-plus-detector gate has been timed~\cite{chen2026taes}. The codec and the tracking pipeline have not been run on it.

\section{Cross-Stage Lessons}
\label{sec:apubound}
Two lessons hold across the stages of the chain. The first is that application-processor work bounds end-to-end time. Node-level profiling of the gate pipeline showed the DPU accounting for about one fifth of the serial time budget before optimization and about half after two bit-exact APU changes, lookup-table pre-processing and threshold-first decoding~\cite{chen2026taes}. The chain shows that this bound is structural. The codec inherits it by construction, because its serial entropy coder is on the APU (Sec.~\ref{sec:entropy}). The tracking pipeline shows it before any APU optimization: the DPU pass is 120.6\,ms of a 575\,ms frame, about one fifth (Fig.~\ref{fig:results}(c)), the fraction the gate pipeline had before its two changes. The practical rule is to profile and optimize the APU side before weighing DPU configurations, because the value of a larger core depends on how much of the time budget the DPU holds~\cite{chen2026taes}.

\label{sec:ptqqat}
The second lesson concerns INT8 quantization. For the detector, post-training quantization matched FP32 accuracy and quantization-aware training gave no gain~\cite{chen2026taes}; this is a property of this toolchain and these models and not a general claim. The codec was quantized the same way, transform by transform, and its INT8 outputs track FP32 at $r{=}0.95$--$0.99$ per transform (Table~\ref{tab:codec}), yet the end-to-end reconstruction loses 5.5\,dB at that width and 7.3\,dB at $N{=}64$~\cite{bui2026jsa} (Sec.~\ref{sec:compression}). Per-tensor INT8 thus bounds the quality of the compression stage by the accelerator's quantization granularity and not by the codec's capacity, as analysed in~\cite{bui2026jsa}.

\section{Mission Envelope and Open Items}
\subsection{Mission envelope from measured figures}
\label{sec:envelope}
In gate mode the module draws 8.78\,W and processes a $2048^2$ window in 1.16\,s, about 10\,J per window~\cite{chen2026taes}. Screening one hundred such windows per orbit therefore costs about 1.0\,kJ (0.28\,Wh). One hundred raw three-band windows are about 1.26\,GB. The fraction the gate would withhold is not carried into this budget, because the held-out test of~\cite{chen2026taes} did not confirm the development-set figure. The share of the compression stage can be composed from the codec timing: at 5.18\,ms per $256^2$ patch (Table~\ref{tab:codec}), the four transforms for one $2048^2$ window take about 0.33\,s on one B1152 core, before the APU-side entropy coder, whose cost has not been measured. With the contact window of about 8.7 minutes (Sec.~\ref{sec:mission}), the number of frames that can be sent down per pass follows once the link rate is fixed. The power and latency figures are measured; the window count is illustrative.

\subsection{Uncharacterized aspects before flight}
\label{sec:uncharacterized}
The following limitations bound the interpretation of the envelope.
\begin{itemize}
  \item Environmental tests are vendor-reported at board level with no standard cited, and DPU behaviour under radiation while loaded has not been observed.
  \item All measurements come from one module, run with memory error correction disabled. Memory cells that returned flipped bits and a core supply below its specified range under load are reported for this unit in~\cite{chen2026taes} and must be corrected before flight use.
  \item Application accuracy is not established at the instrument's ground scale. The detection and gating models were trained and tested on sub-metre imagery, and the gate was not confirmed on held-out windows~\cite{chen2026taes}.
  \item The tracking pipeline was measured on one UAVDT sequence; the method is evaluated over the 20 UAVDT test sequences, in floating point on a GPU, in~\cite{chou2026iceeis}, and the full pipeline has not been run beside a second tenant. For the satellite-video detector only the DPU pass and the input preparation ran on the module.
  \item The entropy coder is specified and not executed, so the end-to-end timing and rate of compression are not measured. The reference-guided chain has run on the module's processor only.
  \item For stages 1, 2, and 4, every Versal figure is a compiler estimate.
  \item Co-execution was measured for two workload pairs. Restoration beside another tenant was not measured, and no per-core attribution was instrumented for the second pair.
  \item The throughput gap of about 30\% between the KV260 and the module on the same DPU IP is unexplained.
  \item The parameters of the target mission are planning values, and the route by which a SAR image would reach the spacecraft is not defined here.
\end{itemize}

\section{Conclusions}
On flight-representative hardware, this paper took a five-stage Earth-observation chain from benchmark models to compiled, executing, measured stages, and recorded where that process stopped. Three findings transfer beyond this module. First, on a fixed-operator INT8 accelerator, admission has to be tested on the device: one DPU subgraph, counted there, and output that agrees with the quantizer's simulation. The toolchain's inspector passes models that the compiler splits or that fall back silently, and one compiled graph that passed every upstream check executed wrongly. Second, a lightweighting checklist derived from one network held for a network with no operators in common, because both met the same hardware constants. Third, application-processor work bounds end-to-end time in the gate, the codec, and the tracking pipeline, so DPU configurations should be weighed after the APU side is optimized.

On the two cores, a mission model and a data-reduction model ran at once with each retaining at least 98.7\% of its solo throughput for the pairs measured (Table~\ref{tab:isolation}). That is a property of separation and not of speed: one larger core on the same device is faster and more efficient for a single model~\cite{chen2026taes}. Before the target mission flies, the stages marked \emph{tbm} in Table~\ref{tab:maturity} must be measured or removed from the chain, the application models must be trained and tested at the instrument's ground scale, and the mission parameters must be sourced.

\acknowledgements
This work was supported in part by the National Science and Technology Council (NSTC), Taiwan, under Grants NSTC 114-2221-E-027-030-MY2 and NSTC 115-2218-E-027-001.

All research ideas, system design, source code, experiments, measurements, conclusions, and the original writing are the authors' own. A large-language-model assistant was used under the authors' direction to help draft, proofread, and refine the manuscript text from material written by the authors. Every statement, number, and conclusion was checked by the authors against the recorded data, and the authors take full responsibility for the content.

\bibliographystyle{IEEEtran}
\bibliography{ref,refs_self}

\thebiography

\begin{biographywithpic}
{Trong-An Bui}{\includegraphics[width=25mm,height=32mm]{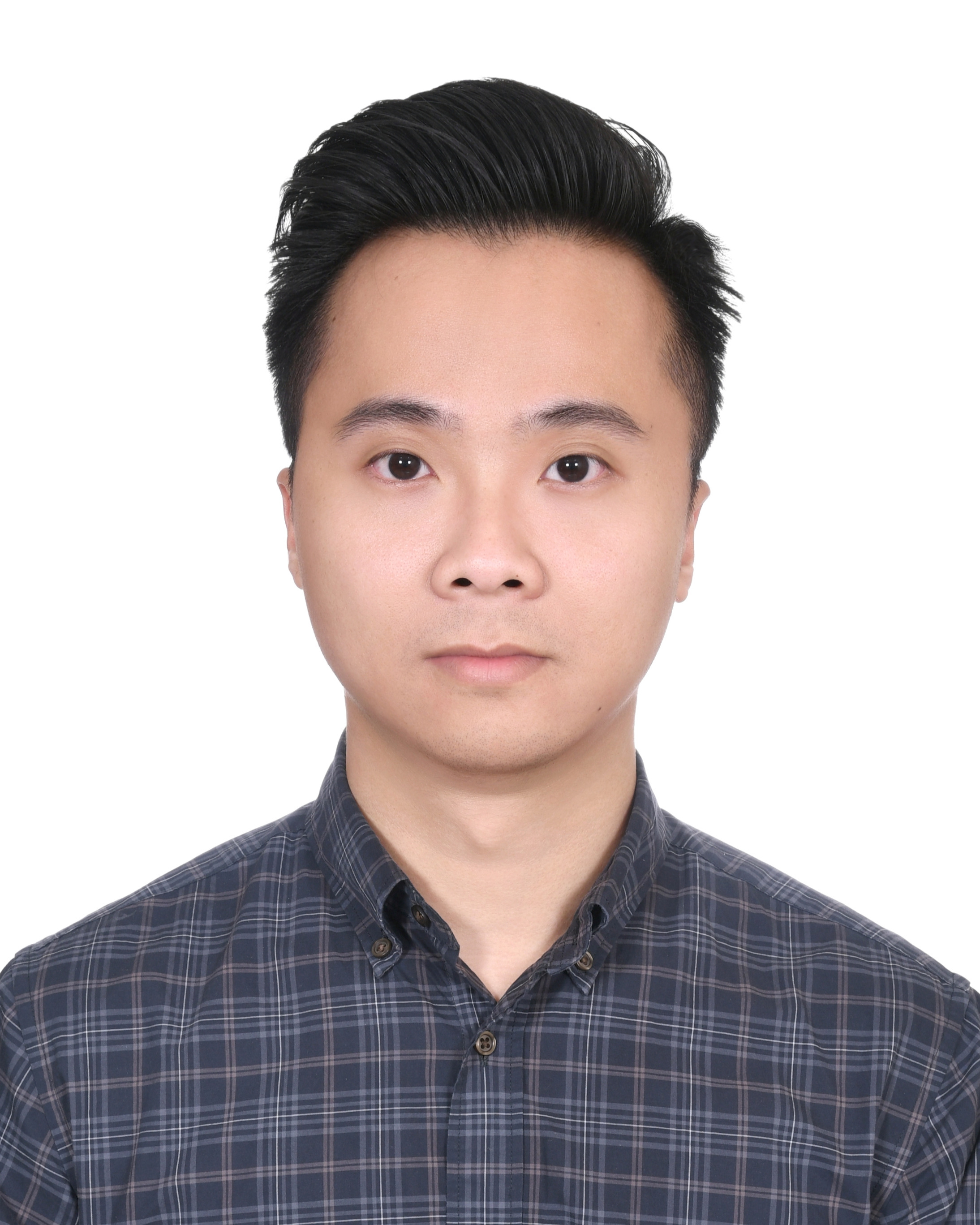}}
(Member, IEEE) received the B.S. degree in computer science from Ho Chi Minh City University of Education, Ho Chi Minh City, Vietnam, in 2015, and the M.S. and Ph.D. degrees in electrical and systems engineering from National Chi Nan University, Nantou, Taiwan, in 2018 and 2022, respectively. He also completed the ICT/SW Expert Training program at the Korea Advanced Institute of Science and Technology (KAIST). From 2022 to 2024, he was a Postdoctoral Researcher with National Taiwan University of Science and Technology, Taipei, Taiwan. He is currently an Assistant Professor with the Institute of Aerospace and System Engineering, National Taipei University of Technology, Taipei, Taiwan. His research interests include edge computing for resource-constrained embedded systems, onboard processing for satellite payloads, deep learning and artificial intelligence, computer vision and image processing, and video coding and data compression. He has participated in collaborative industry--academia projects with the Taiwan Space Agency (TASA), including work related to the Formosat-8 remote sensing payload and CubeSat missions (IRIS-B and Lilium-1/2). He is currently involved in multiple projects on satellite payload and embedded edge-processing technologies for UAV and autonomous systems.
\end{biographywithpic}

\begin{biographywithpic}
{Wei-Ming Chen}{\includegraphics[width=25mm,height=32mm]{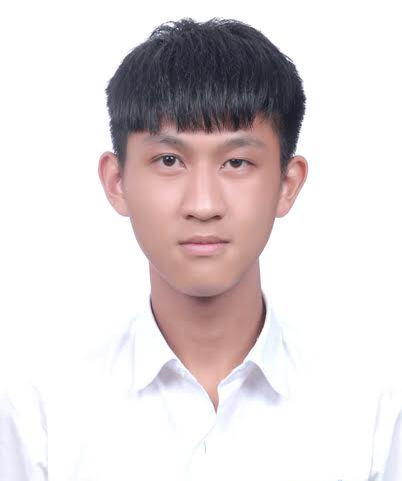}}
is a Master's student in the Department of Electronic Engineering, National Taipei University of Technology, Taipei, Taiwan, co-advised by Prof.\ Hsin-Piao Lin and Asst.\ Prof.\ Trong-An Bui. His thesis research addresses FPGA-based image compression design using deep learning techniques. He has practical experience in system-on-chip design using C and Verilog HDL, with research on integrating deep learning into embedded systems for low-Earth-orbit satellite image compression.
\end{biographywithpic}

\begin{biographywithpic}
{Shu-Hung Chou}{\includegraphics[width=25mm,height=32mm]{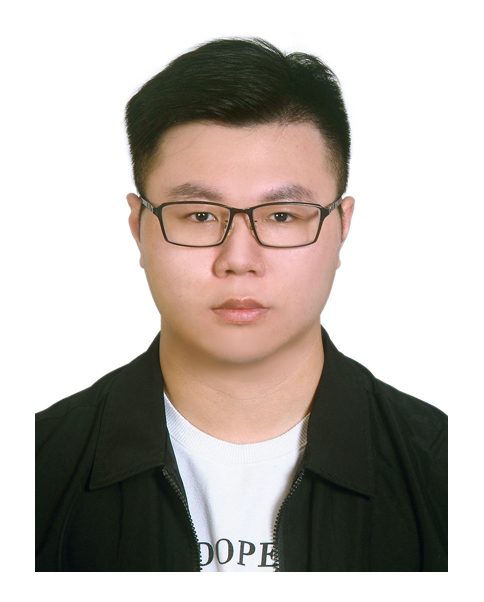}}
is a Master's student at the Institute of Aerospace and System Engineering, National Taipei University of Technology, Taipei, Taiwan. He received his Bachelor's degree in mechanical and mechatronic engineering, with practical development experience in visual servo control, mechatronics integration, and autonomous mobile robots. His current research focuses on deep-learning-based sensor fusion, extracting and combining radar and optical camera features for deployment on FPGA and embedded computing platforms for object detection from unmanned aerial vehicles, with the aim of overcoming the limitations of single-sensor perception in adverse environments.
\end{biographywithpic}

\begin{biographywithpic}
{Fang-Hao Hsu}{\includegraphics[width=25mm,height=32mm]{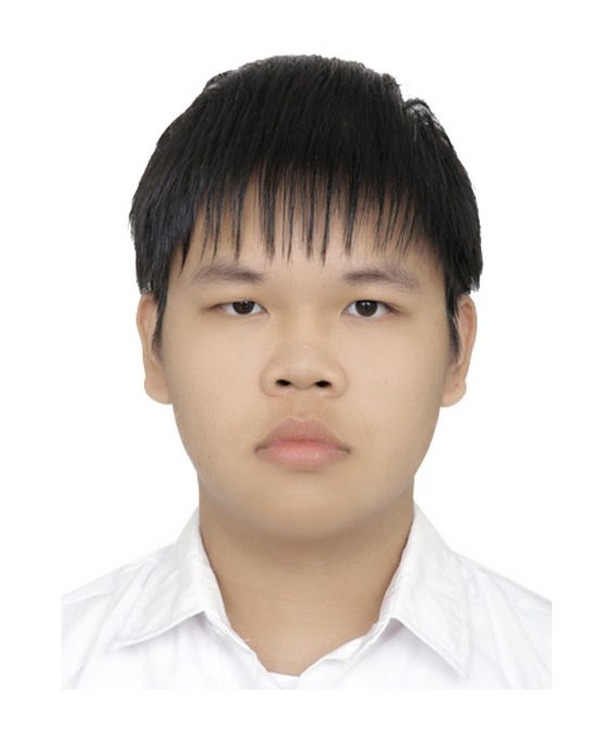}}
is a Master's student at the Institute of Aerospace and System Engineering, National Taipei University of Technology, Taipei, Taiwan. He received his Bachelor's degree in electrical engineering. His current research focuses on deploying image-processing, compression, and restoration algorithms on embedded FPGA systems. His research interests include AI-driven techniques for efficient data processing and the end-to-end deployment of AI models to FPGA and embedded edge devices for real-time applications.
\end{biographywithpic}

\begin{biographywithpic}
{Tien-Yu Chang}{\includegraphics[width=25mm,height=32mm]{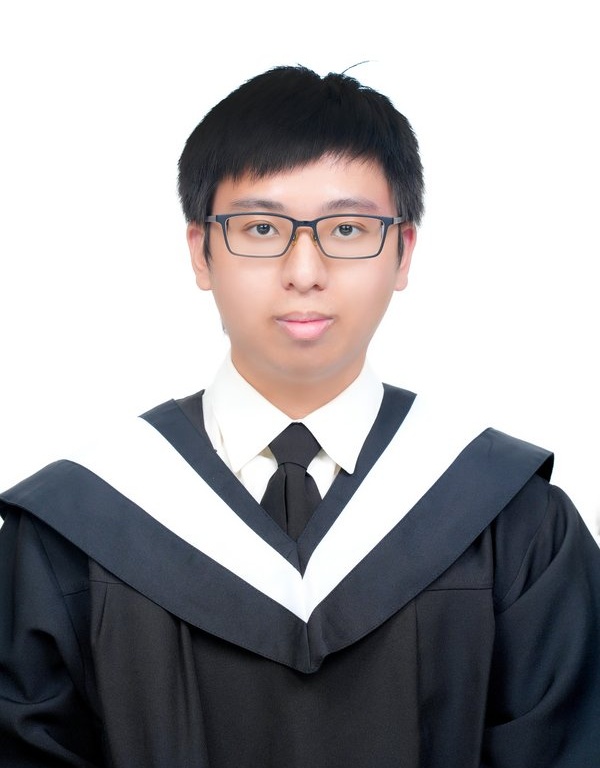}}
is a Master's student at the Institute of Aerospace and System Engineering, National Taipei University of Technology, Taipei, Taiwan. He received his Bachelor's degree in computer science and information engineering. He works on the integration and bring-up of the CubeSat payload platform used in this paper, and his research covers learned image compression and its deployment on FPGA-based embedded systems for onboard processing of satellite imagery.
\end{biographywithpic}

\begin{biographywithpic}
{Hsin-Piao Lin}{\includegraphics[width=25mm,height=32mm]{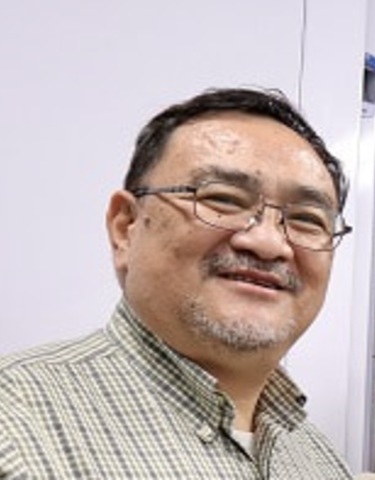}}
received the Ph.D. degree in electrical engineering from the University of Texas at Austin, Austin, TX, USA, in 1997. He joined National Taipei University of Technology (Taipei Tech), Taipei, Taiwan, in 1997, where he has served as an Assistant Professor, Associate Professor, and Professor with the Department of Electronic Engineering, founded the Multi-Antenna System Technology Center, and served as Director of the Continuing Education Division. Since 2023 he has been the founding Director of the Institute of Aerospace and System Engineering. His research interests include air-to-ground and satellite communication systems, non-terrestrial network architectures, radio-wave propagation, and smart antenna systems. He has developed telemetry and ground-tracking systems for sounding rockets since 2009, and communication payloads, satellite operation and tracking ground stations for programmes of the Taiwan Space Agency (TASA), including a multi-orbit nomadic ground station that integrates 5G O-RAN and free-space optical links. Under his direction, the Taipei Tech team designed and built the S-band communication payload of the 6U CubeSat PARUS-6U1 and carried out its system integration, environmental testing, and in-orbit operation; the satellite was launched in March 2026 and established stable contact from orbit.
\end{biographywithpic}

\begin{biographywithpic}
{Yang-Lang Chang}{\includegraphics[width=25mm,height=32mm]{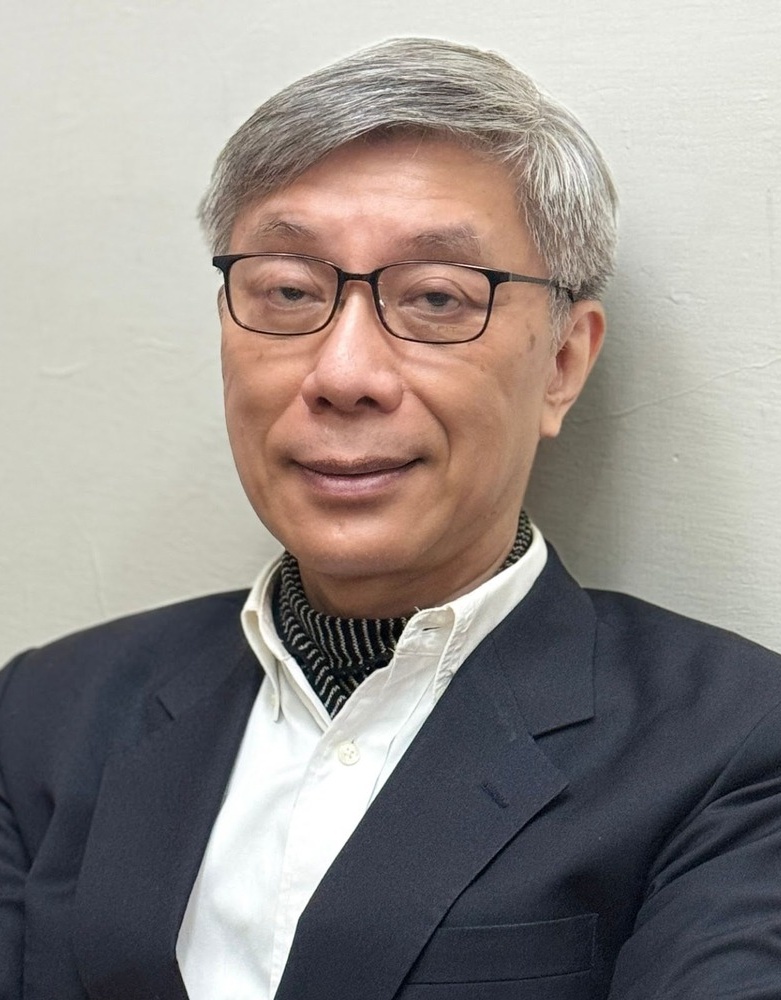}}
received the B.S. degree in electrical engineering in 1987 from Chung Yuan Christian University, Taoyuan, Taiwan, the M.S. degree in computer engineering from Syracuse University, Syracuse, NY, USA, in 1993, and the Ph.D. degree in computer science and information engineering from National Central University, Taoyuan, Taiwan, in 2003. He is a Distinguished Professor with the Department of Electrical Engineering, National Taipei University of Technology, Taipei, Taiwan, and Dean of its College of Electrical Engineering and Computer Science. His research interests include remote sensing, high-performance computing, deep learning, pattern recognition, and image processing.
\end{biographywithpic}

\begin{biographywithpic}
{Shih-Hsuan Yang}{\includegraphics[width=25mm,height=32mm]{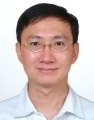}}
received the B.S. degree in electrical engineering from National Taiwan University, Taipei, Taiwan, in 1987, and the M.S. and Ph.D. degrees in electrical engineering and computer science from the University of Michigan, Ann Arbor, MI, USA, in 1990 and 1994, respectively. He joined National Taipei University of Technology, Taipei, Taiwan, in 1994, where he has been a Professor with the Department of Computer Science and Information Engineering since 2006; he chaired the department from 2004 to 2006, served as Provost from 2017 to 2022, and has been Vice President of the university since 2022. His research interests include video coding, multimedia transmission, image processing, and computer vision, and their application to smart devices and anesthetic medicine. He has published more than one hundred technical papers and has led several government- and industry-sponsored integrated research projects on multimedia processing and ICT technologies.
\end{biographywithpic}

\end{document}